\documentclass[preprint,pbalance]{acmart}

\usepackage{array}
\usepackage{fancyvrb}
\AtBeginDocument{%
  }

\DefineVerbatimEnvironment{Highlighting}{Verbatim}{commandchars=\\\{\}}
\newenvironment{Shaded}{}{}
\newcommand{\DecValTok}[1]{\textcolor[rgb]{0.25,0.63,0.44}{#1}}
\newcommand{\KeywordTok}[1]{\textcolor[rgb]{0.00,0.44,0.13}{\textbf{#1}}}
\newcommand{\NormalTok}[1]{#1}
\newcommand{\OperatorTok}[1]{\textcolor[rgb]{0.40,0.40,0.40}{#1}}
\newcommand{\StringTok}[1]{\textcolor[rgb]{0.25,0.44,0.63}{#1}}

\setcopyright{acmlicensed}
\copyrightyear{2027}
\acmYear{2027}
\acmDOI{XXXXXXX.XXXXXXX}
\acmISBN{978-1-4503-XXXX-X/2027/06}

\begin{document}

\title[Time Series and Tabular Foundation Models in BigQuery]{Supporting Time Series and Tabular Foundation Models in BigQuery}

\author{Haoming~Chen, Qiang~Hao, Xi~Cheng, Haiyang~Qi, Jenny~Ortiz, Yuxiang~Li, Jiashang~Liu, Chaoyi~Shen, Zehao~Xu, Omid~Fatemieh, Jing~Jing~Long, Yichen~Zhou, Rajat~Sen, Weihao~Kong, Ayush~Jain, Erez~Louidor~Ilan, Petros~Mol, Abhimanyu~Das, Steve~Thomas, Weijie~Shen}
\affiliation{%
  \institution{Google Inc.}
  \city{Mountain View}
  \state{CA}
  \country{USA}
}

\renewcommand{\shortauthors}{Haoming Chen et al.}

\begin{abstract}
Traditional database machine learning (DBMS-ML) systems rely on task-specific model training, which introduces operational complexity, resource-intensive training phases, and artifact-management overhead. Foundation Models (FMs) for time series (e.g., TimesFM) and tabular data (e.g., TabFM) enable training-free SQL inference---via zero-shot forecasting and in-context learning\allowbreak---directly on database tables. However, integrating multi-hundred-million-parameter models into a distributed query engine like BigQuery presents severe challenges in worker memory consumption, quadratic $O(n^2 + nm^2)$ attention complexity, and distributed execution alignment.

In this paper, we present the design and production deployment of native TimesFM (\texttt{AI.FORECAST}) and TabFM (\texttt{AI.PREDICT}) in BigQuery. To address their distinct computational bottlenecks, we develop tailored execution architectures and systems optimizations: for TabFM, a decoupled two-stage prefill-decode architecture with 1~MB chunked Key-Value cache broadcast, stage-scoped shared-memory reuse, and deterministic class-balanced subsampling eliminates redundant in-context learning across workers and bounds per-worker decode memory; for TimesFM, a one-stage hash-partitioned C++ TFLite runtime delivers a $2.29\times$ speedup over Python PyTorch, while 8-bit integer quantization provides an additional $2.53\times$ resident memory reduction ($4.15\times$ combined) and $3.58\times$ faster cold initialization with a $-0.29\%$ mean MASE shift. We evaluate our system across 56 GIFT-Eval time series benchmarks, enterprise forecasting workloads scaling to 10 million time series, and 51 TabArena tabular tasks. Our results prove the effectiveness of the integration, demonstrating that zero-shot foundation models scale to billions of rows and match or outperform fully trained models like XGBoost without manual training pipelines.
\end{abstract}



\maketitle

\section{Introduction}

Data warehouses like BigQuery \cite{melnik2010dremel, melnik2020dremel} have evolved from analytical engines to platforms that support in-database machine learning \cite{hellerstein2012madlib, park2022raven, kumar2017data}, such as BigQuery ML. Historically, BigQuery ML has supported traditional models such as ARIMA\_PLUS \cite{cheng2025arimaplus} for time series forecasting and XGBoost/DNNs \cite{chen2016xgboost, ke2017lightgbm, prokhorenkova2018catboost, grinsztajn2022why} for tabular classification and regression. While successful, these models require a distinct training phase via a SQL statement (\texttt{CREATE MODEL}) before they can be queried for inference (\texttt{ML.PREDICT} or \texttt{ML.FORECAST}). This workflow introduces several pain points:

\begin{enumerate}
  \item \textbf{Operational Complexity and Training Latency:} Users must manage training pipelines, tune hyperparameters, and wait for multi-minute training jobs before deploying models for inference.
  \item \textbf{Model Artifact and Permission Management:} Traditional BigQuery ML requires ``\texttt{CREATE MODEL}'' privileges and write access to a dataset to store the model artifact. This introduces administrative overhead and permission barriers, especially for read-only users, BI tools, or LLM agents that generate queries dynamically and do not have write access to the database.
  \item \textbf{Data Freshness and Retraining Overhead:} Because predictions are decoupled from continuously updated tables, models quickly become stale as new data arrives, requiring costly and frequent retraining or external synchronization pipelines to maintain accuracy.
\end{enumerate}

The rise of Foundation Models (FMs) \cite{bommasani2021opportunities} offers a new paradigm: zero-shot learning. Models like Google's TimesFM \cite{timesfm2024} and TabFM \cite{kong2026tabfm} are pre-trained on massive corpora (e.g., 100 billion time points for TimesFM and millions of synthetic tables for TabFM) to enable out-of-the-box inference without task-specific model training. Specifically, TimesFM performs zero-shot forecasting directly from historical time series context \cite{ansari2024chronos, woo2024moirai, garza2023timegpt, nie2023patchtst} without fitting per-series parameters (such as ARIMA coefficients), while TabFM performs zero-shot tabular prediction \cite{tabpfn2023, hollmann2025tabpfnv2, qu2025tabicl, kim2024carte, hegselmann2023tabllm} via In-Context Learning (ICL) \cite{vaswani2017attention, brown2020language}, where reference training examples are provided as prompt context alongside test rows to infer labels in a single forward pass.

In this paper, we present BigQuery's production foundation model execution engine, which embeds pre-trained TimesFM (\texttt{AI.FORECAST}) and TabFM (\texttt{AI.PREDICT}) directly inside distributed CPU query workers without any training step. Supporting this integration at warehouse scale introduces three core technical challenges:

\begin{itemize}
  \item \textbf{Memory Constraints:} Serving multi-hundred-million-parameter weights ($\sim$200M parameters for TimesFM 2.5 and $\sim$410M for TabFM 1.0) directly inside shared CPU execution workers---and materializing intermediate Key-Value (KV) caches \cite{pope2023efficiently, kwon2023efficient} for tabular attention---can easily exceed strict per-worker memory limits.
  \item \textbf{Computational Complexity:} Time series forecasting must scale across millions of distinct time series concurrently, while tabular transformers suffer from quadratic $O(n^2 + nm^2)$ attention complexity \cite{vaswani2017attention, dao2022flashattention} with respect to context rows $n$ and columns $m$.
  \item \textbf{Distributed Execution Mismatch:} Relational query engines partition data randomly across hundreds of stateless workers for parallel processing. However, time series forecasting requires contiguous historical context per entity and tabular ICL requires a unified global context across all inference workers, leading to redundant computation and network bottlenecks if executed naively.
\end{itemize}

To address these challenges, we make the following contributions:

\begin{itemize}
  \item We implement an \textbf{in-worker C++ serving architecture} mounting immutable versioned model packages on existing CPU workers, minimizing memory consumption and eliminating external RPCs and cross-service data movement.
  \item We design a \textbf{decoupled, two-stage inference architecture} for TabFM that runs centralized prefill once in Stage~1, broadcasts 1~MB chunked KV-cache tensors over shuffle, and shares a single deserialized cache across Stage~2 worker threads with 1,280-row mini-batching.
  \item We develop \textbf{query-plan-time deterministic class-balanced subsampling} using single-pass 64-bit FarmHash selection to bound Stage~1 memory while preventing rare-class starvation.
  \item We introduce \textbf{model-level runtime and algorithmic optimizations}---isolating C++ TFLite runtime gains ($2.29\times$ speedup) from 8-bit integer quantization ($2.53\times$ additional RAM reduction and $3.58\times$ faster cold initialization; $4.15\times$ combined RAM savings) alongside generalized multi-patch uncertainty propagation in TimesFM, as well as sample-consistent in-model preprocessing and shared-memory KV cache reuse in TabFM.
  \item We conduct \textbf{comprehensive evaluations} across 56 GIFT-Eval time series datasets, enterprise workloads up to 10 million time series, and 51 TabArena benchmarks (curated from OpenML), showing a $4.15\times$ combined memory reduction and $2.29\times$ C++ runtime speedup for TimesFM and demonstrating that TabFM matches or outperforms untuned full-data XGBoost.
\end{itemize}

The remainder of this paper is organized as follows: Section~2 contrasts traditional ML workflows with our zero-shot SQL interfaces; Section~3 presents the distributed execution architectures for TimesFM and TabFM; Section~4 details model-level memory, caching, and sampling optimizations; Section~5 evaluates accuracy and scalability; Section~6 reviews related work; and Section~7 concludes the paper.

\section{Workflows and Interfaces}

\begin{table*}[t]
\centering
\caption{Comparison of Traditional In-DB Training, User-Hosted Remote Endpoints, and Native Zero-Shot In-Worker TVFs.}
\label{tab:bqml_vs_fm}
\begin{tabular}{l>{\raggedright\arraybackslash}p{4.5cm}>{\raggedright\arraybackslash}p{5.0cm}>{\raggedright\arraybackslash}p{4.7cm}}
\toprule
\textbf{Dimension} & \textbf{Traditional BigQuery ML (XGBoost/ARIMA)} & \textbf{User-Hosted Remote Endpoint (\texttt{CREATE MODEL ... REMOTE})} & \textbf{Natively Integrated Foundation Models (TabFM/TimesFM)} \\
\midrule
\textbf{Workflow} & Two-step: \texttt{CREATE MODEL} + \texttt{ML.PREDICT} / \texttt{ML.FORECAST} & Three-step: Deploy endpoint + \texttt{CREATE MODEL} + \texttt{ML.PREDICT} & One-step: \texttt{AI.PREDICT} / \texttt{AI.FORECAST} \\
\textbf{Infra \& Cost} & Serverless; billed for training + inference queries & Always-on endpoints incur idle uptime costs; scale-to-zero endpoints avoid idle billing but incur cold-start provisioning latency & Pays only for active query compute \\
\textbf{Scalability} & High (prediction is row-independent) & External network RPCs (payload \& quota bottlenecks) & In-worker C++ (scales via 1-stage \& 2-stage execution) \\
\textbf{Permission} & Requires dataset write (\texttt{CREATE MODEL}) & Requires endpoint admin, cloud connection \& dataset write & Read-only (\texttt{SELECT}) access only; plug-and-play \\
\bottomrule
\end{tabular}
\end{table*}

We compare the traditional BigQuery ML workflows (which require model creation) with the new foundation model interfaces (which operate on-the-fly).

\subsection{Traditional vs. Foundation Model Workflows}

Previously, BigQuery AI/ML users had two options for machine learning in SQL \cite{hellerstein2012madlib, park2022raven}:
\begin{enumerate}
  \item \textbf{In-Database Training:} A two-step workflow that first trains and stores a dataset-specific model via \texttt{CREATE MODEL}---such as XGBoost \cite{chen2016xgboost} for tabular data or ARIMA \cite{box2015time, hyndman2008automatic} for time series---followed by \texttt{ML.PREDICT} or \texttt{ML.FORECAST}. This requires managing model artifacts, waiting for heavy training jobs, and granting dataset write permissions, which is a barrier for Business Intelligence (BI) users and read-only agentic tools.
  \item \textbf{User-Hosted Remote Endpoints:} A three-step workflow that deploys a model to an external endpoint (e.g., Vertex AI) and registers a proxy via \texttt{CREATE MODEL ... REMOTE}, requiring users to manage external infrastructure, pay for idle capacity (or incur scale-to-zero cold-start latency), and send data across network boundaries.
\end{enumerate}

By contrast, BigQuery's native foundation model integration embeds pre-trained weights directly into execution workers and exposes them through stateless, read-only Table-Valued Functions (TVFs), as summarized in Table~\ref{tab:bqml_vs_fm}.

\subsection{Zero-Shot FM Interfaces}

We introduce native SQL functions to expose these foundation models directly to users, aligning with the ``one-step'' prediction paradigm.

\subsubsection{AI.FORECAST}

For time series forecasting (e.g., forecasting daily sales per store), \texttt{AI.FORECAST} operates as a Table-Valued Function (TVF) that bypasses model creation, taking the target metric column (\texttt{data\_\allowbreak col}), time column (\texttt{timestamp\_\allowbreak col}), entity identifier column(s) (\texttt{id\_\allowbreak cols}, such as \texttt{series\_\allowbreak id} or \texttt{store\_\allowbreak id}), and the number of future time steps to predict (\texttt{horizon}):

\begin{Shaded}
\begin{Highlighting}[]
\KeywordTok{SELECT} \OperatorTok{*}\NormalTok{ }\KeywordTok{FROM}\NormalTok{ AI.FORECAST(}
\NormalTok{  TABLE my\_dataset.history\_table,}
\NormalTok{  data\_col }\OperatorTok{=>}\NormalTok{ }\StringTok{"value"}\NormalTok{,}
\NormalTok{  timestamp\_col }\OperatorTok{=>}\NormalTok{ }\StringTok{"date"}\NormalTok{,}
\NormalTok{  id\_cols }\OperatorTok{=>}\NormalTok{ [}\StringTok{"series\_id"}\NormalTok{],}
\NormalTok{  horizon }\OperatorTok{=>}\NormalTok{ }\DecValTok{30}
\NormalTok{);}
\end{Highlighting}
\end{Shaded}

\subsubsection{AI.PREDICT}

For tabular classification and regression, the \texttt{AI.PREDICT} function performs training-free in-context conditioning (prefill) on reference rows from \texttt{training\_table} and predicts target labels (\texttt{label\_col}) for \texttt{prediction\_table} in a single query:

\begin{Shaded}
\begin{Highlighting}[]
\KeywordTok{SELECT} \OperatorTok{*}\NormalTok{ }\KeywordTok{FROM}\NormalTok{ AI.PREDICT(}
\NormalTok{  TABLE my\_dataset.training\_table,}
\NormalTok{  TABLE my\_dataset.prediction\_table,}
\NormalTok{  label\_col }\OperatorTok{=>}\NormalTok{ }\StringTok{"churn"}
\NormalTok{);}
\end{Highlighting}
\end{Shaded}

\begin{figure*}[t]
\centering
\includegraphics[width=0.65\textwidth]{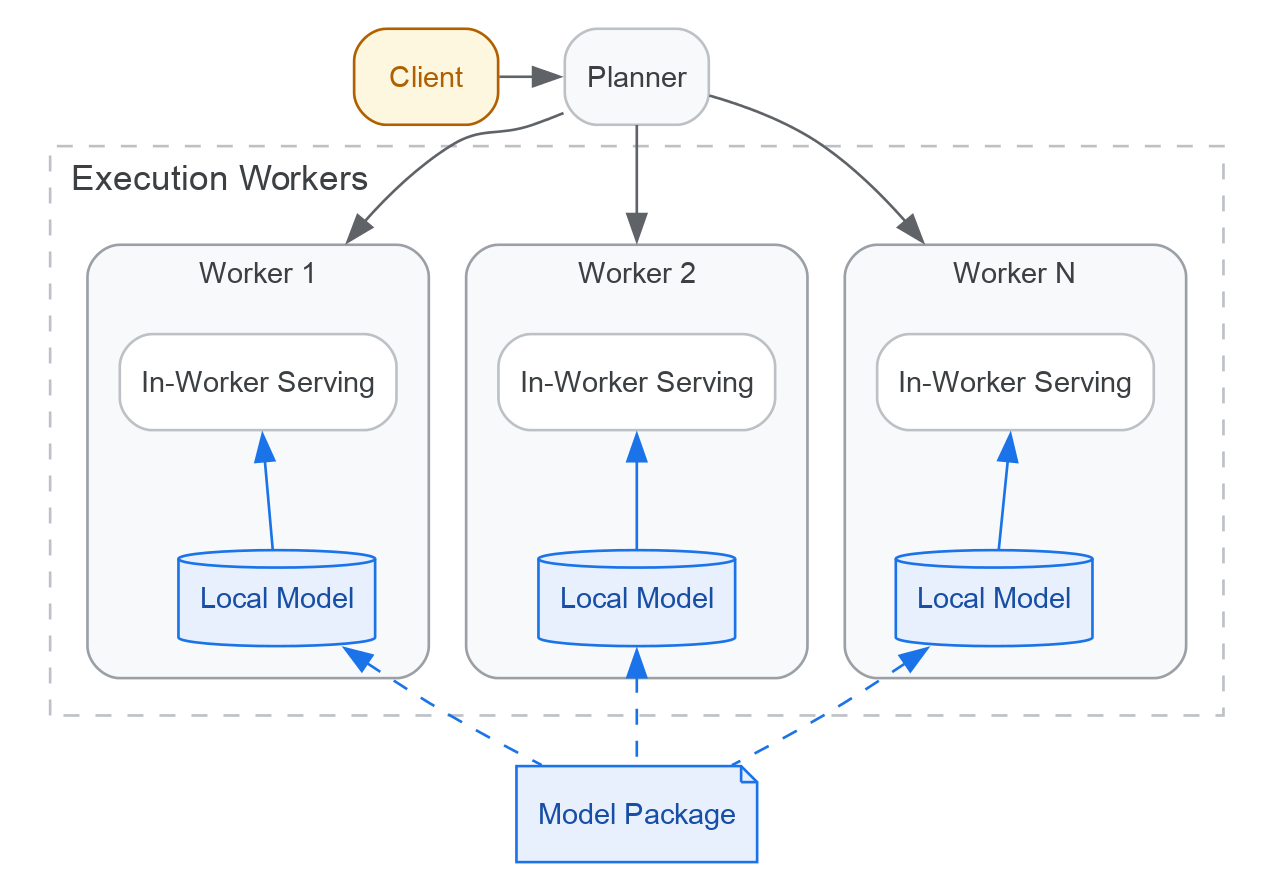}
\caption{Model Deployment and Co-Located Serving Architecture in BigQuery. Pre-trained foundation model packages are mounted locally on execution workers for in-worker C++ inference without external RPC calls.}
\Description{Architecture diagram showing a client submitting a SQL query to the BigQuery planner, which dispatches execution to parallel workers that each load a locally mounted foundation model package for in-worker C++ serving.}
\label{fig:model_deployment}
\end{figure*}

\section{System Architecture}

\subsection{Model Deployment and Serving Infrastructure}

To minimize latency and keep customer table data strictly within BigQuery's security and processing boundary, we integrate foundation models directly into BigQuery's distributed query engine \cite{melnik2010dremel, melnik2020dremel} rather than calling external endpoints (Figure~\ref{fig:model_deployment}).

To support zero-shot SQL functions without external RPC dependencies, pre-trained foundation model weights (TimesFM 2.0/2.5 and TabFM 1.0) are packaged as immutable, versioned container data artifacts and mounted directly into the local read-only filesystem of distributed query execution workers via Borg \cite{verma2015borg}. When a Coordinator plans a query containing \texttt{AI.FORECAST} or \texttt{AI.PREDICT}, it dispatches execution stages to workers that already host the model artifacts locally. This co-location eliminates network transfer of multi-hundred-megabyte model weights at query runtime and enables native in-process C++ inference within each execution worker. Each execution worker is a multi-threaded process, and we use ``worker'' and ``thread'' consistently throughout the paper.

\subsection{One-Stage Distributed Execution for TimesFM}

\begin{figure*}[t]
\centering
\includegraphics[width=0.85\textwidth]{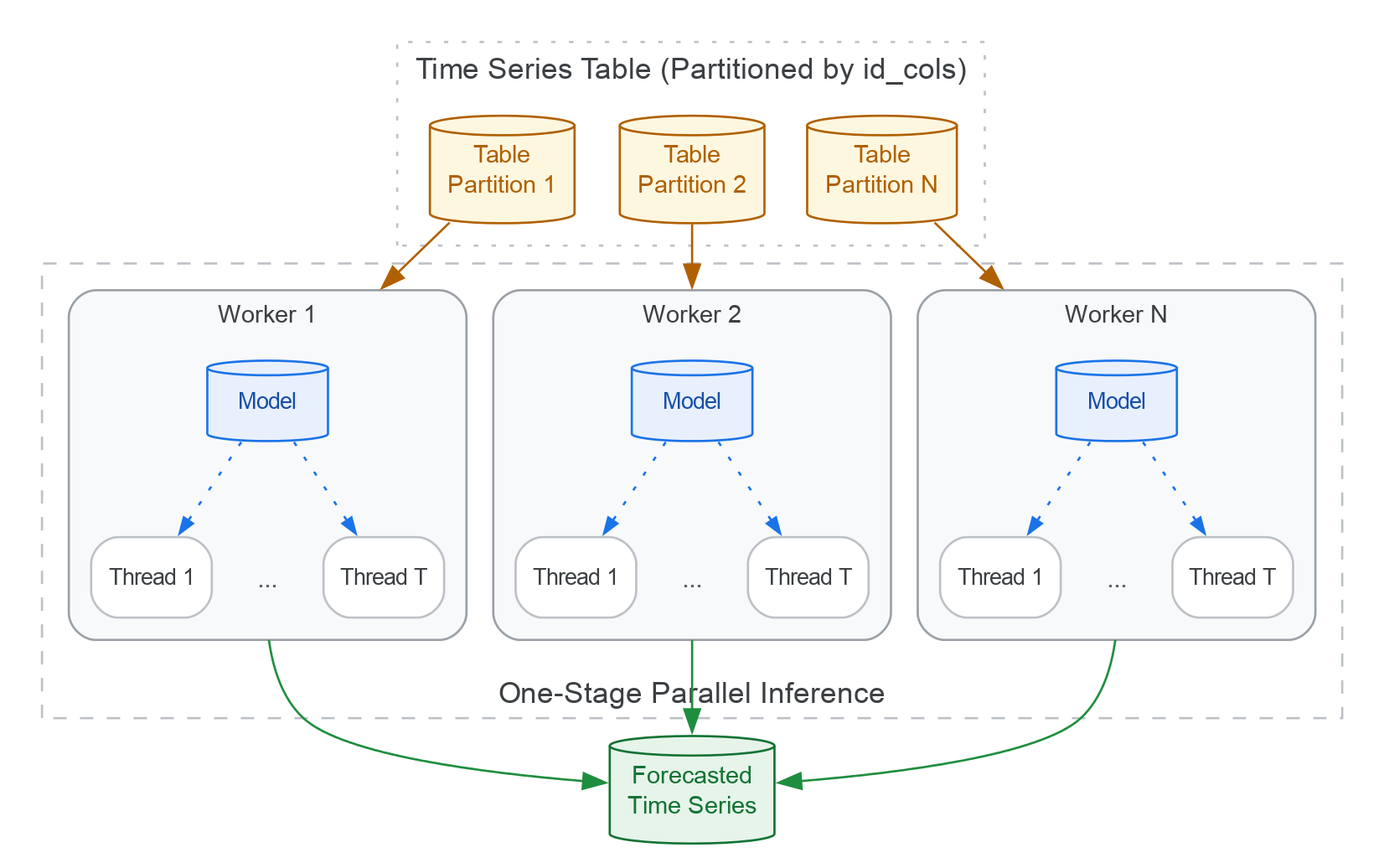}
\caption{One-Stage Distributed Execution for TimesFM in BigQuery. Time series are hash-partitioned by \texttt{id\_cols} across workers for parallel in-worker quantized TFLite inference.}
\Description{Dataflow diagram of one-stage TimesFM execution where a time series table partitioned by entity identifier columns routes partitions to parallel workers, each sharing an in-memory quantized model across threads to emit forecasted time series.}
\label{fig:timesfm_one_stage}
\end{figure*}

Time series forecasting naturally decomposes by entity (for example, forecasting sales per \texttt{store\_id} or \texttt{item\_id}), allowing BigQuery to execute \texttt{AI.FORECAST} in a single distributed stage (Figure~\ref{fig:timesfm_one_stage}):

\begin{itemize}
  \item \textbf{Hash Partitioning, Regularization, and Skew Bounding:} Input rows are deduplicated on timestamps and pre-aggregated into a bounded chronological window of at most $L = 15{,}360$ recent points (\texttt{ORDER BY timestamp DESC LIMIT} $L$, within TimesFM's 16K token cap) before and during hash-partitioning by \texttt{id\_cols}. Because local pre-aggregation prunes excess history prior to shuffle and caps each series at $\le 15{,}360$ values ($\sim$120~KB), heavy-tailed ``whale'' entities with millions of raw records cannot cause shuffle blowups, worker OOMs, or unbounded straggler latency. Missing timestamps are regularized via automatic frequency inference and linear interpolation prior to patched encoding.
  \item \textbf{Concurrent Multi-Query In-Worker Inference:} Each execution worker maintains a process-wide interpreter cache that shares a single read-only copy of the 8-bit quantized TimesFM model (221~MB weights; $\sim$381~MB resident footprint) across all worker threads and concurrent \texttt{AI.FORECAST} queries, allocating only lightweight per-thread arena state per active series. Because BigQuery already operates a massive multi-tenant fleet of CPU workers for analytical query processing, running quantized C++ inference on CPUs utilizes existing warehouse infrastructure elastically without provisioning dedicated GPU clusters.
  \item \textbf{Direct Output Generation:} Decoded predictions are un-normalized, paired with future timestamps and prediction intervals, and emitted directly to the parent SQL query or output table.
\end{itemize}

\begin{figure*}[t]
\centering
\includegraphics[width=0.85\textwidth]{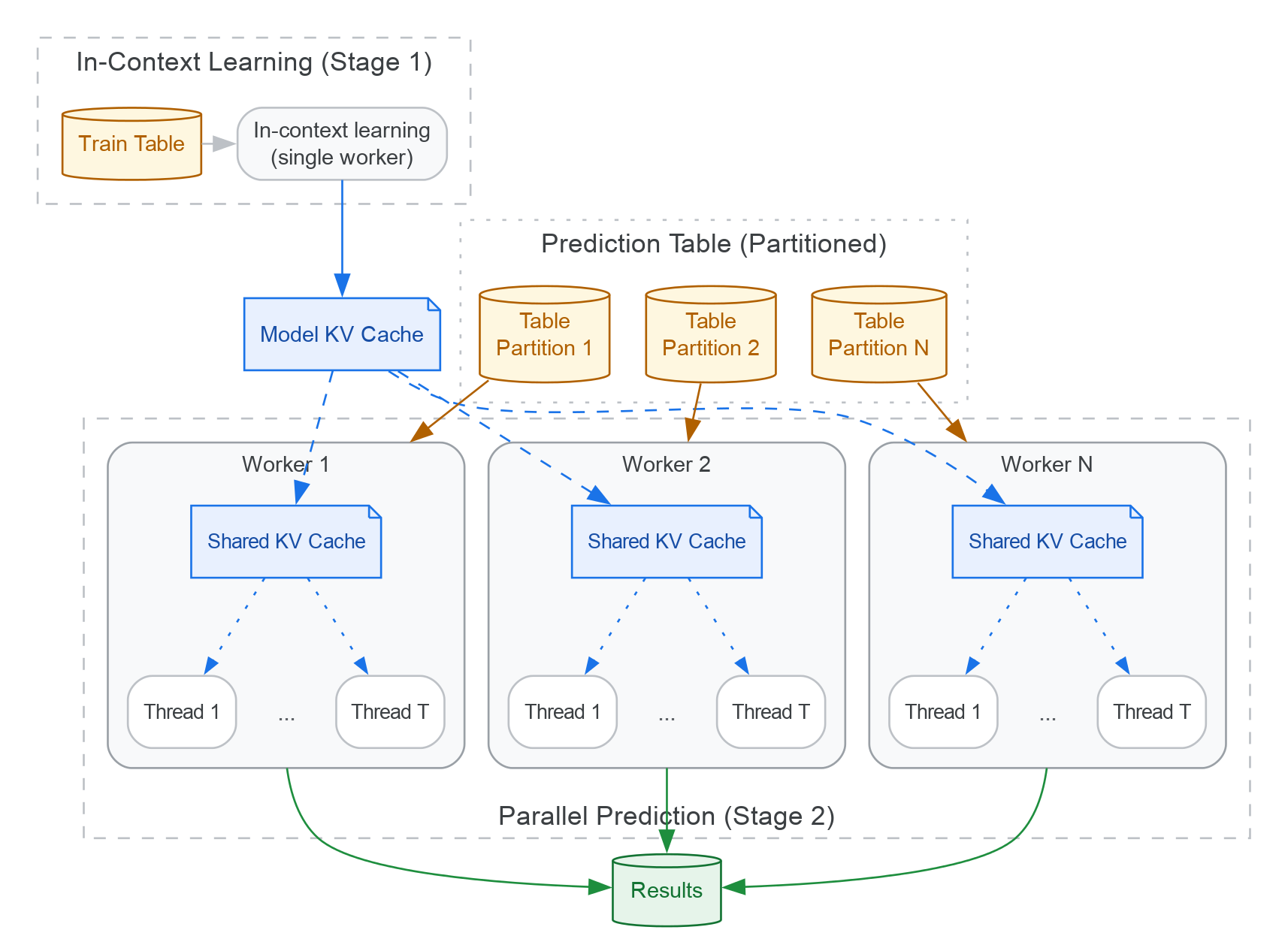}
\caption{Decoupled two-stage execution architecture for TabFM in BigQuery. Stage~1 performs centralized In-Context Learning (Prefill) on sampled training rows to materialize the compressed Key-Value (KV) cache and preprocessing metadata, which are partitioned into 1~MB chunks and broadcast via distributed shuffle to Stage~2 workers for parallel mini-batch decoding.}
\Description{Dataflow diagram of two-stage TabFM execution where Stage 1 runs in-context prefill on a single worker to produce a serialized KV cache, and broadcasts that shared KV cache to parallel Stage 2 workers that decode partitioned prediction table rows across threads.}
\label{fig:tabfm_two_stage}
\end{figure*}

\subsection{Two-Stage Distributed Execution for TabFM}

In TabFM, inference consists of two phases: \emph{prefill}, which runs self-attention over labeled training rows once and stores each row's per-layer attention keys and values as a Key-Value (KV) cache \cite{pope2023efficiently, kwon2023efficient}, and \emph{decode}, where each test row attends to that cached context to predict its label. Naively executing TabFM in a single distributed stage---where every inference worker independently scans the training table and runs prefill---fails for three reasons: (1) quadratic $O(n^2)$ prefill compute is duplicated across all workers; (2) every worker incurs peak prefill memory ($\sim$5.1~GB, Section~\ref{sec:tabfm_eval_lat}); and (3) independent workers can produce inconsistent feature normalization or categorical vocabularies. To eliminate these bottlenecks, we decouple TabFM execution into two distributed stages (Figure~\ref{fig:tabfm_two_stage}).

\subsubsection{Stage 1: Centralized In-Context Prefill}

A single worker in Stage~1 scans the training table, applies query-plan-time deterministic sampling (Section~\ref{sec:sampling}) to bound quadratic attention memory on large tables, and runs the model's prefill pass once. This materializes the intermediate KV cache, categorical vocabulary dictionary, and feature normalization statistics, after which the model bundle is unloaded to reclaim memory.

Stage~1 serializes the resulting KV cache and preprocessing metadata into fixed-size binary chunks (e.g., 1~MB) to respect shuffle message limits before broadcasting them over the distributed shuffle network.

\subsubsection{Stage 2: Distributed Decoding}

Because test rows attend only to the frozen training KV cache and not to one another, Stage~2 partitions the prediction table across parallel workers:

\begin{itemize}
  \item \textbf{Stage-Scoped Singleton Deserialization:} On each Stage~2 worker, a stage-scoped cache (keyed by query and stage ID) reassembles the 1~MB broadcast chunks once per worker process and shares the resulting read-only KV tensors across all worker threads. Immediately after constructing the native tensors, the worker releases the serialized chunk buffers to avoid double-buffering memory spikes and evicts the cache automatically at stage completion.
  \item \textbf{Bounded 1,280-Row Mini-Batching and Multi-Query Isolation:} Parallel worker threads evaluate test partitions in vectorized mini-batches capped at 1,280 rows, resetting intermediate activation buffers after each batch so per-worker decode memory remains flat regardless of prediction table cardinality. Under concurrent multi-query \texttt{AI.PREDICT} traffic, each query holds an isolated KV cache while sharing read-only model weight pages in the OS page cache, and BigQuery's slot manager enforces per-task memory reservations across workers.
\end{itemize}

\section{Model Optimizations}

\subsection{TimesFM Optimizations}

To run TimesFM efficiently within worker memory limits, we implement the following optimizations:

\begin{itemize}
  \item \textbf{C++ TFLite Runtime and INT8 Quantization:} Running TimesFM in C++ TFLite \cite{david2021tflite} with XNNPACK kernels and 8-bit integer weight quantization \cite{jacob2018quantization, dettmers2022llmint8} shrinks disk size by $3.56\times$ (786~MB to 221~MB), accelerates cold initialization by $3.58\times$, and reduces resident memory by $4.15\times$ compared to Python PyTorch.
  \item \textbf{Multithreaded Execution:} Each worker forecasts multiple independent time series in parallel across CPU threads while sharing a single in-memory copy of the model weights.
  \item \textbf{General Multi-Patch Uncertainty Propagation:} TimesFM's decoder outputs $P = 128$ steps per forward pass (median $\hat{y}_{0.50}$ and quantiles $\hat{y}_{0.10}, \hat{y}_{0.90}$). For horizons $H > 128$ (supported up to $H = 10{,}000$), autoregressive rolling feeds predicted medians back as context, which would collapse uncertainty in later patches if unadjusted. For any step $t = 128k + r$ with patch $k = \lfloor (t - 1) / 128 \rfloor \ge 0$ and offset $r \in \{1, \dots, 128\}$, we extract asymmetric half-normal scales $\tilde{\sigma}_{\mathrm{side}}^{(k)}[r] = |\hat{y}_{0.50}^{(k)}[r] - \hat{y}_{q_{\mathrm{side}}}^{(k)}[r]| / \Phi^{-1}(0.90)$ for $\mathrm{side} \in \{\mathrm{low}, \mathrm{high}\}$ ($q_{\mathrm{low}} = 0.10, q_{\mathrm{high}} = 0.90$, where $\Phi^{-1}$ is the standard normal inverse CDF) and accumulate scale across all $k$ preceding patch boundaries via $\sigma_{\mathrm{side}}[128k + r] = \sum_{j=0}^{k-1} \tilde{\sigma}_{\mathrm{side}}^{(j)}[128] + \tilde{\sigma}_{\mathrm{side}}^{(k)}[r]$. For a user-specified confidence level $c \in (0, 1)$, \texttt{AI.FORECAST} outputs $[\hat{y}_{0.50}[t] - z_c\sigma_{\mathrm{low}}[t],\; \hat{y}_{0.50}[t] + z_c\sigma_{\mathrm{high}}[t]]$ with $z_c = \Phi^{-1}((1 + c)/2)$.
\end{itemize}

\begin{figure*}[t]
\centering
\includegraphics[width=\textwidth]{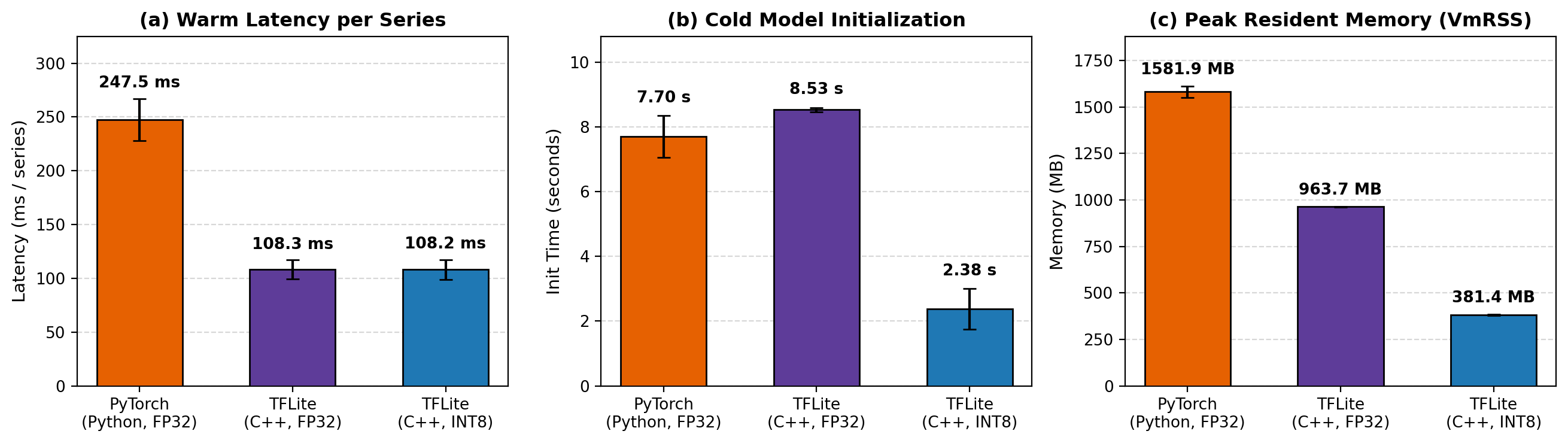}
\caption{Controlled three-way TimesFM 2.5 ablation across Python PyTorch (FP32), C++ TFLite (FP32), and C++ TFLite (INT8): (a) warm per-series latency, (b) local-mount cold initialization time, and (c) peak resident memory (\texttt{VmRSS}, $\pm 1\sigma$ over 5 runs).}
\Description{Three-panel bar chart comparing Python PyTorch FP32, C++ TFLite FP32, and C++ TFLite INT8 across warm latency per series (247.5 ms, 108.3 ms, 108.2 ms), cold initialization time (7.70 s, 8.53 s, 2.38 s), and peak resident memory VmRSS (1581.9 MB, 963.7 MB, 381.4 MB).}
\label{fig:timesfm_quant_perf}
\end{figure*}

\subsection{TabFM Optimizations}\label{sec:sampling}

To execute TabFM's cross-row attention within strict worker memory limits, we implement the following optimizations:

\begin{itemize}
  \item \textbf{KV Cache Compression and Shared-Memory Reuse:} We merge Key and Value states into a single contiguous tensor and reduce intermediate projection dimensions to 128. On Stage~2 workers, a process-level stage-state cache singleton reassembles the broadcast KV cache once in shared memory and exposes an immutable read-only pointer, reducing per-worker memory across $T$ concurrent threads from $O(T \times M_{\mathrm{kv}})$ to $O(M_{\mathrm{kv}})$.
  \item \textbf{Sample-Consistent In-Model Preprocessing:} To prevent train-test skew across stages, Stage~1 computes global training statistics (means, standard deviations, imputation medians, and categorical vocabularies) inside the model graph and broadcasts this metadata header alongside the KV cache chunks.
  \item \textbf{Weights Quantization:} Post-training quantization \cite{jacob2018quantization, dettmers2022llmint8} converts FP32 weights to FP16 (and INT8 for categorical embeddings), shrinking the resident model footprint by $4\times$ (from $\sim$600~MB to $\sim$150~MB).
  \item \textbf{Deterministic Class-Balanced Subsampling:} To prevent prefill OOMs, the planner caps context rows at $N_{\mathrm{sample}} = \min(N_{\mathrm{limit}},\, C_{\mathrm{max}} / m)$ (for $m$ feature columns; default $C_{\mathrm{max}} = 50{,}000$ cells, configurable up to $1{,}000{,}000$) using a deterministic feature hash. Regression takes a top-$N$ slice, while classification prevents rare-class starvation via either \emph{Random Sampling with Label Guarantee} (at least one row per class) or \emph{Class-Balanced Subsampling}, which allocates each class $c$ (with $N_c$ training rows) a share of $N_{\mathrm{sample}}$ proportional to weight $w_c = N_c^\alpha$---yielding Stratified ($\alpha = 1.0$), Square Root ($\alpha = 0.5$), or Balanced ($\alpha = 0.0$) quotas---rounded to integers (at least one row per class) via largest-remainder rounding \cite{balinski1982fair}.
\end{itemize}

\section{Experimental Evaluation}

\subsection{TimesFM Evaluation}

\subsubsection{Memory and Latency for Quantized Model}\label{sec:timesfm_mem_lat}

We evaluate TimesFM 2.5 on the GIFT-Eval benchmark suite \cite{aksu2024gifteval}, a comprehensive, widely adopted standard for evaluating zero-shot time series foundation models without pre-training data leakage across 56 diverse datasets spanning 7 domains (e.g., energy, finance, and traffic). To compare the memory and latency improvements in BigQuery's CPU serving compared to the open-source non-quantized PyTorch baseline, we evaluate inference latency (ms per time series) and resident memory footprint (MB). The result is in Figure~\ref{fig:timesfm_quant_perf}.

To decouple runtime gains from numerical quantization, we run a controlled three-way ablation of TimesFM 2.5 across all 56 GIFT-Eval datasets \cite{aksu2024gifteval} (147,902 series, 7 domains): (A)~Python PyTorch (FP32), (B)~C++ TFLite (FP32), and (C)~C++ TFLite (INT8 weights with dynamic INT8 activations) on an identical Intel Xeon @ 2.20~GHz (AVX2+FMA) host with 4 threads, batch size 1, max context 2,048, and patch horizon 128 over 5 repetitions (Figure~\ref{fig:timesfm_quant_perf}):

\begin{itemize}
  \item \textbf{C++ Runtime Effect (A $\to$ B):} Moving from Python PyTorch FP32 to C++ TFLite FP32 with XNNPACK accounts for the $2.29\times$ warm inference speedup (247.5~ms to 108.3~ms/series) and reduces resident \texttt{VmRSS} by $1.64\times$ (1,581.9~MB to 963.7~MB; process peak RSS drops $2.44\times$ from 2,347~MB to 960~MB) with identical accuracy ($+0.00003\%$ mean MASE diff).
  \item \textbf{INT8 Quantization Effect (B $\to$ C):} Holding the C++ TFLite runtime fixed, INT8 quantization shrinks disk size by $3.56\times$ (786~MB to 221~MB), speeds local-mount cold initialization by $3.58\times$ (8.53~s to 2.38~s; uncached init drops from 46.4~s in PyTorch to 13.8~s), and cuts \texttt{VmRSS} by an additional $2.53\times$ (963.7~MB to 381.4~MB), while warm AVX2 latency stays matched (108.2~ms). Combined (A $\to$ C), C++ TFLite INT8 delivers a $2.29\times$ speedup and $4.15\times$ RAM reduction ($-75.9\%$).
\end{itemize}

\begin{figure*}[t]
\centering
\includegraphics[width=\textwidth]{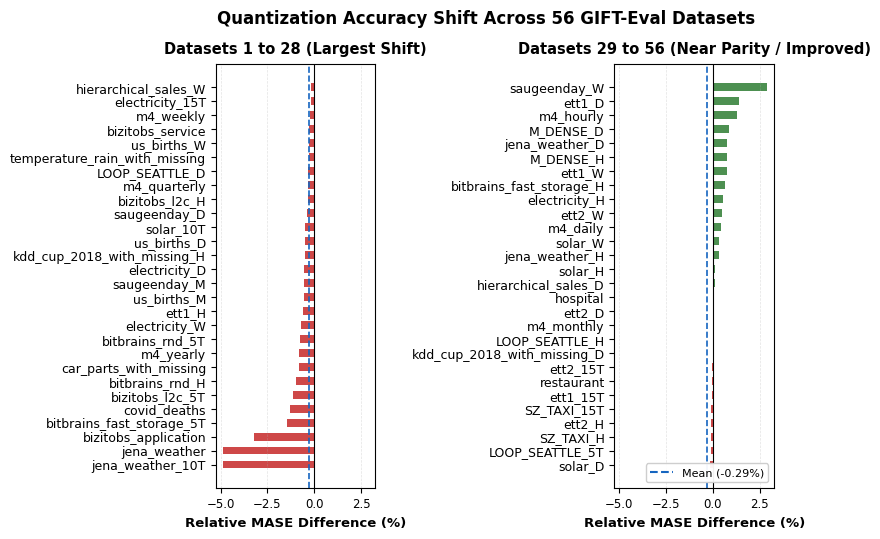}
\caption{This figure illustrates the full per-dataset breakdown of relative MASE differences. Coupled with the $4.15\times$ RAM reduction and $2.29\times$ latency speedup reported in the previous section, these findings confirm that post-training quantization achieves a favorable efficiency--accuracy trade-off between database serving efficiency and foundation model accuracy.}
\Description{Two-column horizontal bar chart showing relative MASE percentage differences across all 56 GIFT-Eval datasets, spanning from -4.87 percent on jena\_weather\_10T to +2.87 percent on saugeenday\_W with a mean shift of -0.29 percent.}
\label{fig:timesfm_quant_acc}
\end{figure*}

\subsubsection{Accuracy for Quantized Model}

Using the same GIFT-Eval benchmark suite \cite{aksu2024gifteval}, we evaluate the impact of post-training 8-bit integer quantization on point-forecasting accuracy across all 56 task configurations (Figure~\ref{fig:timesfm_quant_acc}). To assess quality retention, we compare the Mean Absolute Scaled Error (MASE) \cite{hyndman2006another} of our production Quantized C++ TFLite engine against the unquantized PyTorch FP32 baseline. The relative MASE difference for each dataset is defined as:

\begin{equation}
\Delta\mathrm{MASE}_{\mathrm{rel}} = \frac{\mathrm{MASE}_{\mathrm{unquant}} - \mathrm{MASE}_{\mathrm{quant}}}{\mathrm{MASE}_{\mathrm{unquant}}} \times 100\%
\end{equation}

\begin{figure*}[t]
\centering
\includegraphics[width=0.72\textwidth]{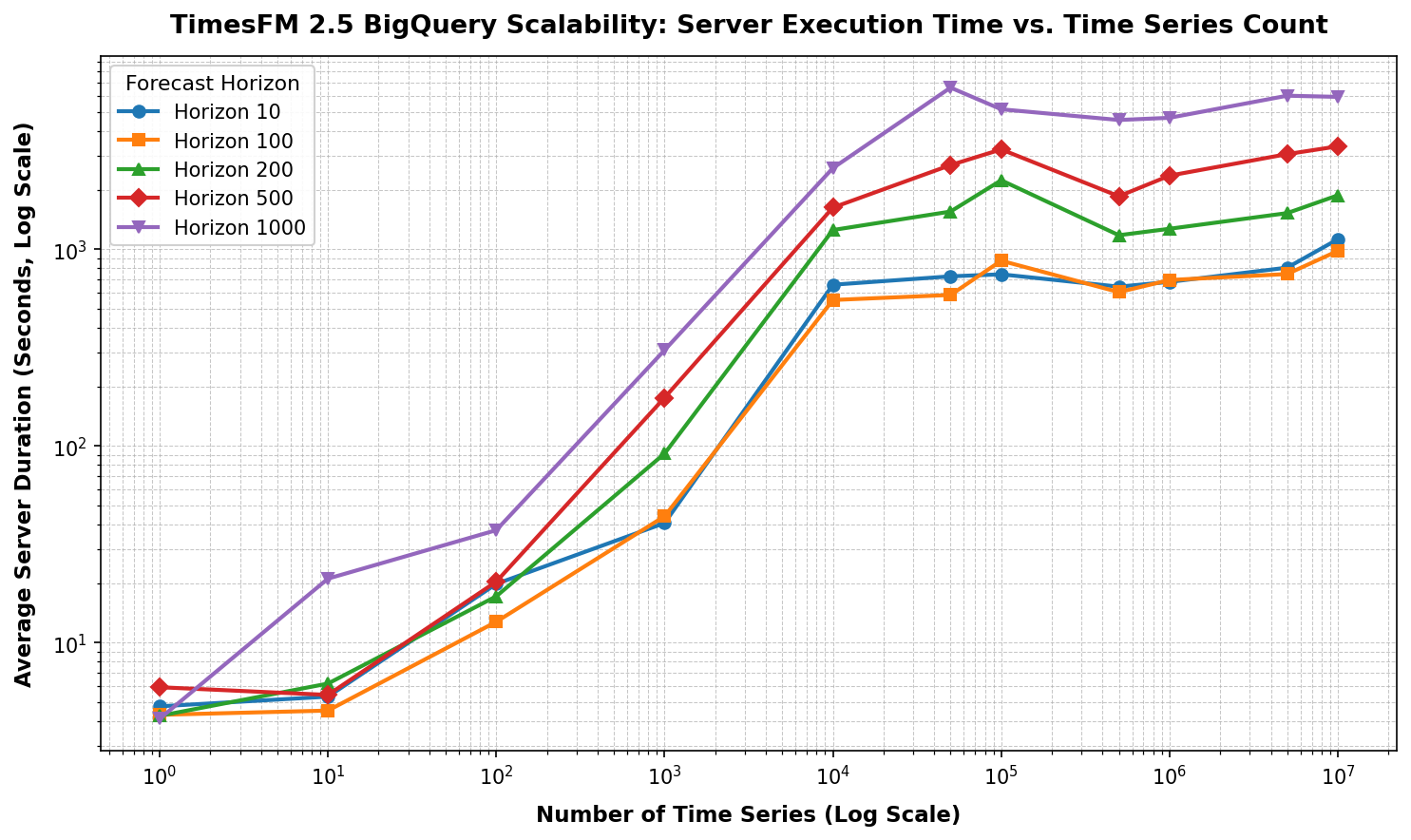}
\caption{Wall-clock server execution time of TimesFM 2.5 \texttt{AI.FORECAST} in BigQuery across time series dataset scale and forecast horizons.}
\Description{Log-log line chart of BigQuery server execution duration in seconds versus number of time series from 1 to 10 million for five forecast horizons (10, 100, 200, 500, and 1000), showing a latency plateau between 10,000 and 1,000,000 series.}
\label{fig:timesfm_scalability}
\end{figure*}

Across the 56 datasets, the overall mean relative MASE difference is $-0.29\%$ (with a median shift of $-0.15\%$ and a standard deviation of $1.21\%$). This tight distribution confirms that 8-bit integer weight quantization introduces virtually zero numerical degradation. In fact, 100\% of all 56 datasets lie within a narrow $\pm 5.0\%$ error corridor (range $[-4.87\%, +2.87\%]$), with 83.9\% (47 datasets) displaying near-exact parity within $\pm 1.0\%$, and 55.4\% (31 datasets) shifting by less than $\pm 0.5\%$. On certain datasets (e.g., \textit{saugeenday\_W} at $+2.87\%$ and \textit{ett1\_D} at $+1.40\%$), integer quantization acts as an implicit numerical regularizer, while the largest negative shifts (up to $-4.87\%$ on \textit{jena\_weather\_10T} and \textit{jena\_weather}) occur on high-frequency meteorological series where a small baseline MASE denominator amplifies minor INT8 rounding differences.

\subsubsection{Scalability in BigQuery}

\begin{figure*}[t]
\centering
\includegraphics[width=\textwidth]{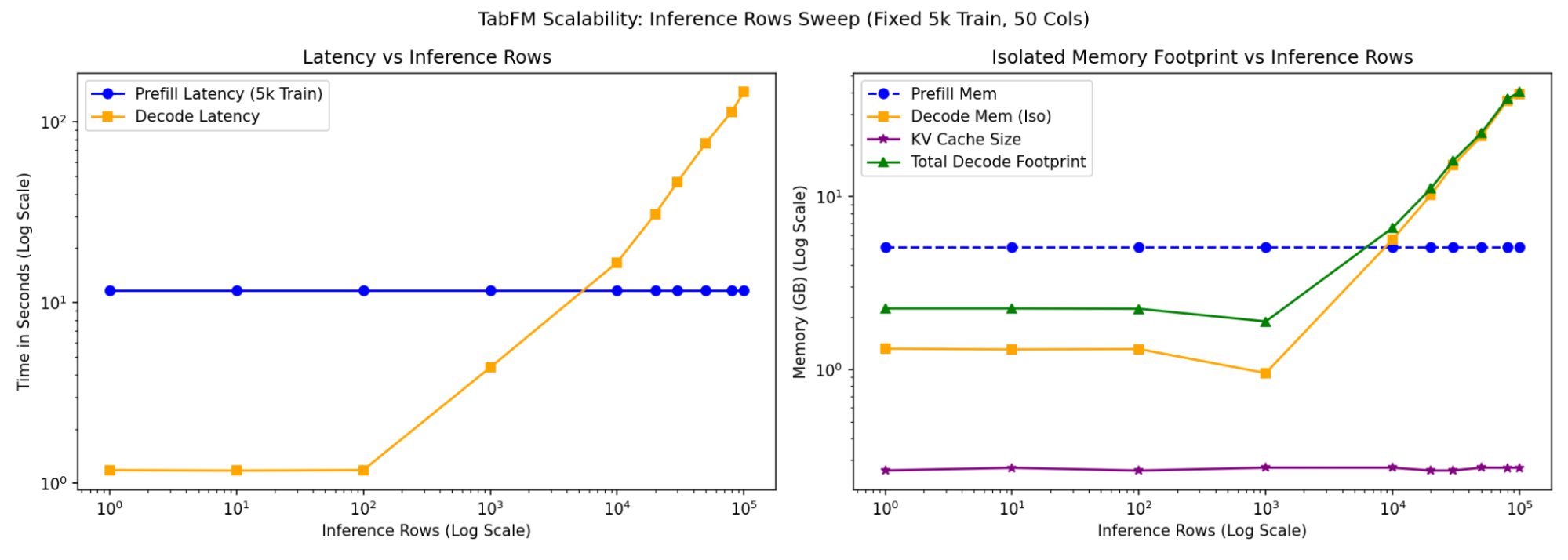}
\caption{TabFM Stage~1 (prefill) and Stage~2 (decode) latency (left) and memory footprint (right) across inference row scales.}
\Description{Two-panel log-log line chart across 1 to 100,000 inference rows showing constant Stage 1 prefill latency (~11.5 s) and linear Stage 2 decode latency scaling on the left, and prefill memory, KV cache size, and unbatched decode memory scaling on the right.}
\label{fig:tabfm_inference_sweep}
\end{figure*}

To evaluate the scalability and distributed execution efficiency of native zero-shot foundation model inference in BigQuery, we benchmarked the \texttt{AI.FORECAST} function with the TimesFM 2.5 model on the Iowa Liquor Sales public dataset. We systematically varied both dataset scale and prediction horizons across 11 order-of-magnitude scale tiers---ranging from 1 time series (85 rows) up to 10 million time series (1.18 Billion input rows / 593 Million data points)---and 5 forecast horizons ($H = 10, 100, 200, 500, 1000$). Each experiment configuration was repeated three times to report average wall-clock server duration and total slot time. The plot of wall-clock latency is in Figure~\ref{fig:timesfm_scalability}.

\textbf{Dataset Scale vs.\ Wall-Clock Latency.} For small workloads ($N \le 100$ time series), latency is bounded by static planning and model-loading overhead (4.1~s to 37.3~s). From 10K to 1M series ($100\times$ data), wall-clock latency at $H = 10$ plateaus at $\sim$661--746~s as BigQuery scales average concurrent slots proportionally from 3.9 to 109.2 (2.58K to 74.6K slot-seconds), keeping per-worker load constant. At 10M series, $H = 10$ completes in 1,124.7~s ($\sim$18.7~min), sustaining 1.05M input rows/s across 1,373 average slots.

\textbf{Impact of Forecast Horizon.} Latency grows predictably with autoregressive decoding patches: at 100K series, wall time increases from 746.2~s ($H = 10$) to 874.9~s ($H = 100$), 2,243.7~s ($H = 200$), 3,220.6~s ($H = 500$), and 5,151.3~s ($H = 1000$). At the largest tier (10M series, $H = 1000$), BigQuery generates 10 billion forecast points in 5,956.1~s ($\sim$1.65 hours) using 17.67M slot-seconds (4,909 slot-hours across 2,967 average slots, or 1.68M forecast points/s and 0.49 slot-hours per thousand 1,000-step forecasts).

\subsection{TabFM Evaluation}

\begin{figure*}[t]
\centering
\includegraphics[width=0.68\textwidth]{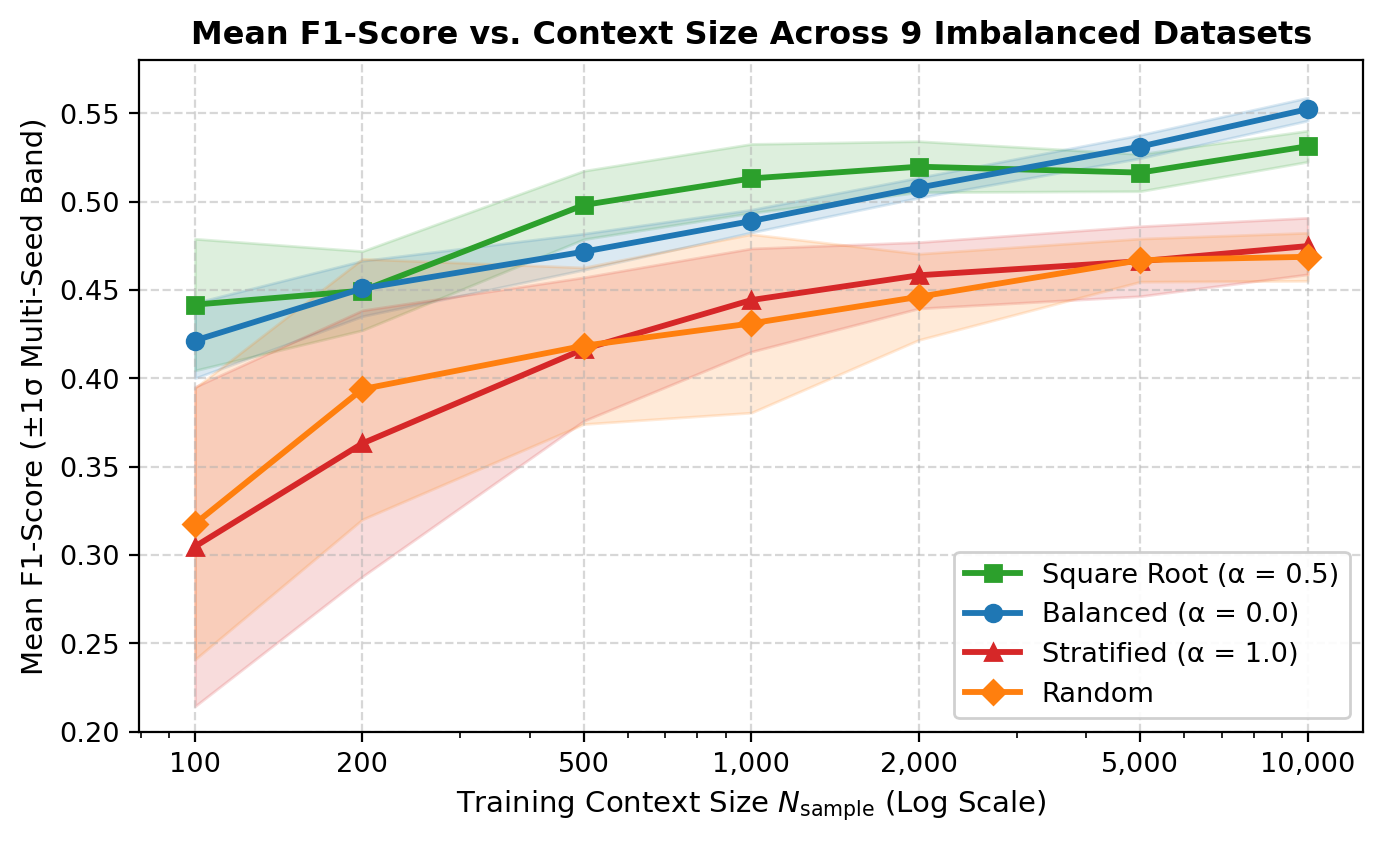}
\caption{Equal-weighted mean F1-score ($\pm 1\sigma$ multi-seed band) across training context sizes (100 to 10,000 rows) under four sampling strategies over 9 imbalanced TabArena datasets.}
\Description{Line chart with plus-or-minus one standard deviation shaded bands comparing Square Root, Balanced, Stratified, and Random subsampling from 100 to 10,000 training context rows, showing Square Root leading at 100 to 2,000 rows and Balanced reaching the highest F1 of 0.552 at 10,000 rows.}
\label{fig:tabfm_downsample_f1}
\end{figure*}

\begin{figure*}[t]
\centering
\includegraphics[width=0.41\textwidth]{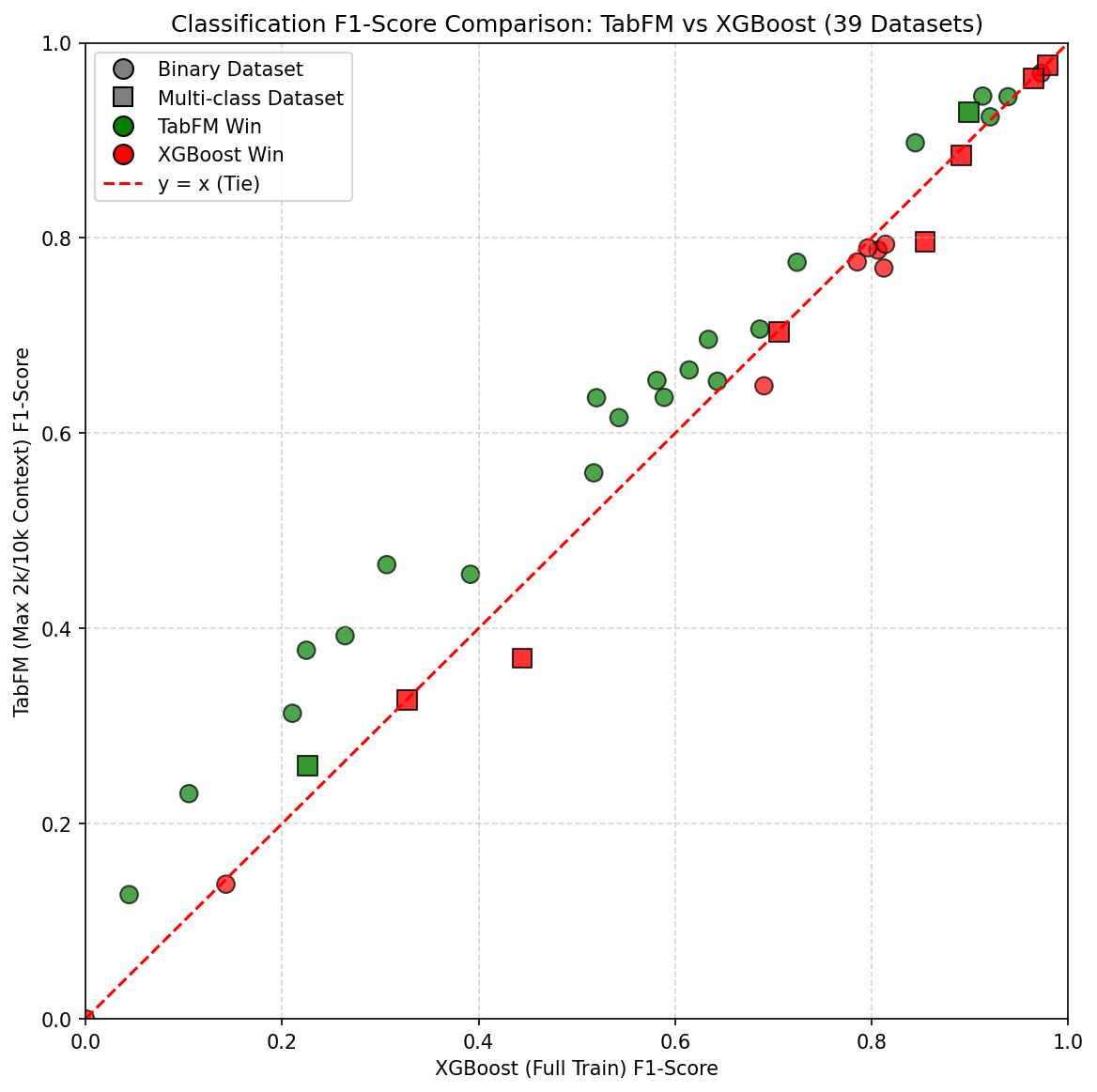}\hspace{0.04\textwidth}%
\includegraphics[width=0.41\textwidth]{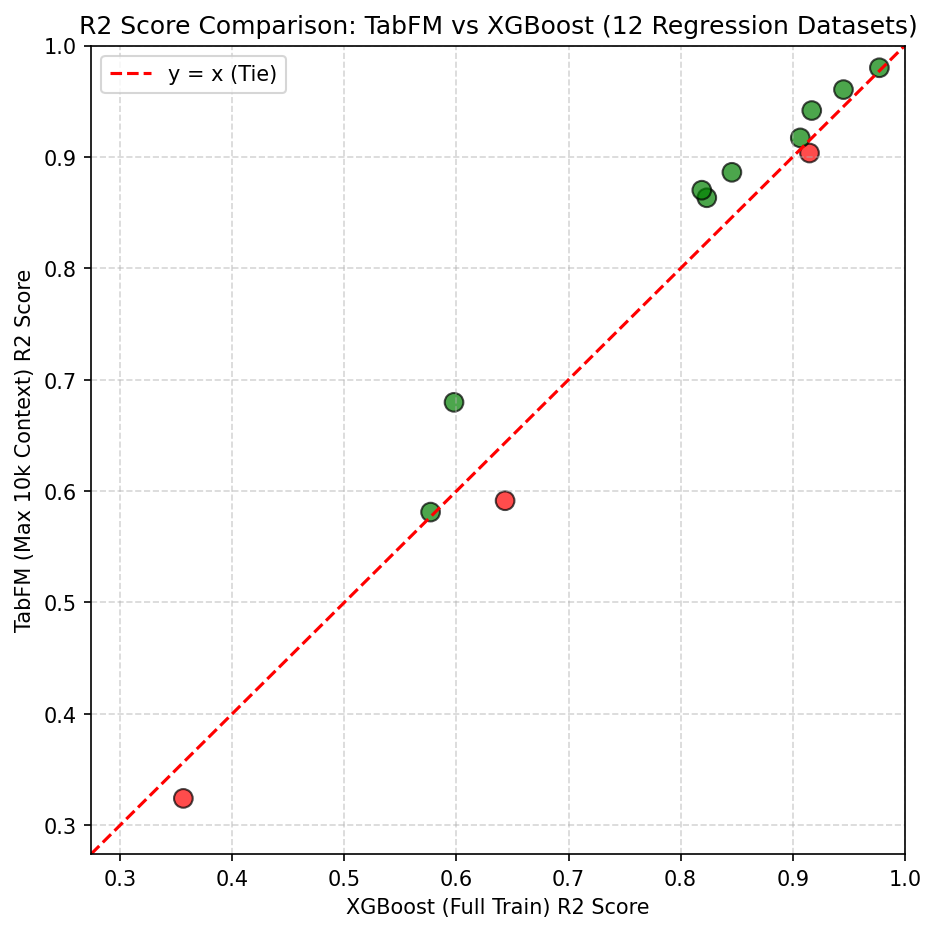}
\caption{Accuracy comparison between TabFM and BigQuery's XGBoost on classification (left) and regression (right) datasets.}
\Description{Two parity scatter plots comparing zero-shot TabFM on the y-axis against full-data XGBoost on the x-axis: F1-scores across 39 classification datasets on the left and R2 scores across 12 regression datasets on the right, with the majority of points above the y = x parity line.}
\label{fig:tabfm_xgb_comparison}
\end{figure*}

\subsubsection{Latency / Memory / Scalability}\label{sec:tabfm_eval_lat}

We evaluate TabFM's CPU latency and resident memory scalability across varying inference row counts and feature dimensions (Figure~\ref{fig:tabfm_inference_sweep}):

\begin{itemize}
  \item \textbf{Inference Row Scaling:} Fixing the training context to 5,000 rows and 50 features while sweeping prediction rows from 1 to 100,000, Stage~1 prefill latency remains constant at $\sim$11.5~s (5.1~GB peak RAM, 300~MB KV cache). Stage~2 decode latency is bounded by runtime overhead ($\sim$1.2~s) up to 100 rows and scales linearly thereafter from 4.5~s (1,000 rows) to $\sim$150~s (100,000 rows). Unbatched decode memory remains steady at $\sim$2.2~GB up to 1,000 rows before growing to $\sim$42~GB at 100,000 rows, validating our 1,280-row mini-batching strategy on Stage~2 workers.
  \item \textbf{Feature Column Scaling:} Fixing 1,000 training and 10,000 test rows while sweeping features from 1 to 100 columns, prefill and decode latencies scale modestly from 1.0~s to 5.4~s and 4.5~s to 21.5~s, respectively, while the KV cache stays below 0.1~GB and decode memory scales from 1.7~GB to 10.4~GB.
\end{itemize}

\textbf{Distributed Scalability in BigQuery.} In distributed BigQuery \texttt{AI.PREDICT} execution on the same 50-feature workload (5,000 training rows subsampled to 1,000 context rows in Stage~1, and 100,000 prediction rows), Stage~1 serializes a 59~MB KV cache once and broadcasts it across Stage~2 workers, cutting end-to-end wall-clock latency by $11.2\times$ from 773.5~s (1 worker) to 68.9~s (64 workers). Compared to a single-stage baseline that replicates prefill on each worker, this decoupled two-stage execution reduces total query slot consumption by $9.0\times$ at 32 workers.

\subsubsection{Downsample}

We evaluate the effect of training context size (prefill rows from 100 to 10,000) and sampling strategies (Random, Stratified, Balanced, Square Root) across 9 TabArena benchmark datasets \cite{vanschoren2014openml, erickson2025tabarena}.

Figure~\ref{fig:tabfm_downsample_f1} reports equal-weighted mean F1-scores with $\pm 1\sigma$ multi-seed variability bands across the 9 imbalanced TabArena datasets with at least 10,000 training rows (\textit{APSFailure}, \textit{Amazon\_\allowbreak employee\_\allowbreak access}, \textit{Diabetes130US}, \textit{GiveMeSomeCredit}, \textit{HR\_\allowbreak Analytics\_\allowbreak Job\_\allowbreak Change}, \textit{bank-marketing}, \textit{credit\_\allowbreak card\_\allowbreak clients\_\allowbreak default}, \textit{customer\_\allowbreak satisfaction\_\allowbreak in\_\allowbreak airline}, and \textit{kddcup09\_\allowbreak appetency}). Random and Stratified ($\alpha = 1.0$) sampling suffer from minority-class starvation and wide seed variance at small budgets (0.305--0.318 F1 at 100 rows, $\pm 0.077$--$0.090$ $1\sigma$), plateauing early at 0.469 (Random) and 0.475 (Stratified) at 10,000 rows. By contrast, Square Root ($\alpha = 0.5$) achieves the highest mean F1 across small-to-medium budgets (0.442 at 100 rows and 0.498--0.520 across 500--2,000 rows, reaching 0.531 at 10,000 rows), while Balanced ($\alpha = 0.0$) exhibits the tightest multi-seed stability ($\pm 0.021$ at 100 rows) and rises monotonically from 0.422 to 0.552 at 10,000 rows (with $1\sigma < 0.009$ at 10K rows for both strategies).

\subsubsection{Accuracy}

Figure~\ref{fig:tabfm_xgb_comparison} compares zero-shot TabFM against BigQuery's production XGBoost baseline \cite{chen2016xgboost} trained on full datasets across 51 TabArena benchmarks \cite{erickson2025tabarena} (curated from OpenML \cite{vanschoren2014openml}). Across 39 classification datasets (left), TabFM with at most 2,000 context rows consistently matches or outperforms full-data XGBoost (most points lie above the $y = x$ parity line), particularly on harder tasks with lower baseline F1-scores. Across 12 regression tasks (right), TabFM capped at 10,000 context rows achieves comparable or higher $R^2$ scores (exceeding 0.90 on high-signal tasks) without hyperparameter tuning or manual feature engineering.

\section{Related Work}

\textbf{In-Database Machine Learning.} Cloud data warehouses and lakehouse engines \cite{melnik2010dremel, melnik2020dremel, dageville2016snowflake, armbrust2021lakehouse} increasingly integrate machine learning with relational analytics \cite{hellerstein2012madlib, park2022raven, kumar2017data}, ranging from SQL-based iterative training in MADlib \cite{hellerstein2012madlib} and query-inference co-optimization in Raven \cite{park2022raven} to commercial DDL workflows (\texttt{CREATE MODEL} in BigQuery ML, Snowflake ML, and Redshift ML). However, existing systems rely either on a stateful train-then-predict lifecycle over lightweight, row-independent models (such as ARIMA \cite{box2015time, hyndman2008automatic} and GBDTs \cite{chen2016xgboost, ke2017lightgbm, prokhorenkova2018catboost}) or on network RPCs to external model endpoints. Our work instead embeds multi-hundred-million-parameter foundation models directly inside stateless CPU query workers for training-free SQL inference without model artifacts or cross-service data movement.

\textbf{Time Series and Tabular Foundation Models.} Recent time series transformers---including PatchTST \cite{nie2023patchtst}, TimeGPT-1 \cite{garza2023timegpt}, Chronos \cite{ansari2024chronos}, Moirai \cite{woo2024moirai}, and TimesFM \cite{timesfm2024}---achieve strong zero-shot forecasting accuracy on benchmarks such as GIFT-Eval \cite{aksu2024gifteval} without per-series parameter fitting. Similarly, while GBDTs \cite{chen2016xgboost, ke2017lightgbm, prokhorenkova2018catboost, grinsztajn2022why} remain strong tabular baselines on OpenML \cite{vanschoren2014openml} and TabArena \cite{erickson2025tabarena}, transformer in-context learning (ICL) \cite{vaswani2017attention, brown2020language} has enabled tabular foundation models---such as TabLLM \cite{hegselmann2023tabllm}, CARTE \cite{kim2024carte}, TabPFN \cite{tabpfn2023, hollmann2025tabpfnv2}, TabICL \cite{qu2025tabicl}, and TabFM \cite{kong2026tabfm}---that infer test labels from reference rows in a single forward pass. Unlike prior standalone single-node runtimes that hit $O(n^2 + nm^2)$ memory and class-starvation bottlenecks at scale, our engine executes both TimesFM and TabFM natively across distributed SQL workers on billion-row tables.

\textbf{Transformer Serving vs.\ Relational State Broadcast.} Systems techniques such as KV-cache reuse \cite{pope2023efficiently}, PagedAttention \cite{kwon2023efficient}, FlashAttention \cite{dao2022flashattention}, and 8-bit quantization \cite{david2021tflite, jacob2018quantization, dettmers2022llmint8} target stateful, GPU-backed LLM serving clusters where each prompt's KV cache typically serves a single request sequence. Conversely, relational broadcast joins replicate raw build tuples, which would still force every probe worker to recompute $O(n^2)$ self-attention. Our TabFM algebrizer introduces an asymmetric operator split: it pushes non-linear cross-row self-attention and sample-consistent encoding below the broadcast boundary, broadcasting 1~MB attention KV chunks through relational shuffle into zero-double-buffer stage-state singletons alongside process-wide weight sharing and deterministic class-balanced subsampling \cite{balinski1982fair}.

\section{Conclusion and Future Work}

We presented the integration of TimesFM \cite{timesfm2024} and TabFM \cite{kong2026tabfm} into BigQuery \cite{melnik2010dremel, melnik2020dremel}, enabling zero-shot time-series forecasting and tabular prediction natively in SQL. Unlike traditional in-database ML systems \cite{hellerstein2012madlib, park2022raven, kumar2017data} that rely on an iterative train-then-predict loop, to our knowledge, our work provides the first production cloud warehouse integration executing zero-shot time-series and in-context tabular foundation models directly inside stateless CPU query workers---overcoming worker memory limits and quadratic attention bottlenecks through an in-worker quantized C++ runtime for TimesFM and a decoupled two-stage prefill-decode architecture with class-balanced subsampling for TabFM. Controlled ablations and benchmarks show that pairing C++ TFLite ($2.29\times$ speedup) with INT8 quantization ($2.53\times$ additional RAM reduction, $4.15\times$ combined) scales \texttt{AI.FORECAST} to 10M series and 10B forecast points, while two-stage KV broadcast, 1,280-row mini-batching, and Square Root class-balanced subsampling match or outperform untuned full-data XGBoost across 51 TabArena benchmarks.

Currently, both TimesFM and TabFM execute on CPU workers, where TabFM's cross-row attention remains computa\-tion-heavy. In future work, we plan to offload TabFM serving to hardware accelerators (e.g., GPUs/TPUs) to further reduce end-to-end inference latency and support larger context windows.

\bibliographystyle{ACM-Reference-Format}
\bibliography{references}

\end{document}